\documentclass[aps,prd,twocolumn,superscriptaddress,showpacs,nofootinbib,floatfix]{revtex4-2}

\usepackage{graphicx}
\usepackage{amsmath,amssymb,bm}
\usepackage{booktabs}
\usepackage{multirow}
\usepackage[table]{xcolor}
\usepackage{hyperref}
\usepackage{tcolorbox}
\usepackage{float}
\hypersetup{colorlinks=true,linkcolor=blue,citecolor=blue,urlcolor=blue}
\usepackage{microtype}
\newif\ifshownotes
\shownotestrue          % <-- set to \shownotesfalse for the submission version

\newcounter{anote}

\newcommand{\GeV}{\,\mathrm{GeV}}

\begin{document}

\title{Charmonium spectroscopy and decay observables from a physics-informed
       quantum neural network}

\author{Tariq Mahmood}
\email{tariqmahmood.chep@pu.edu.pk}
\affiliation{Centre for High Energy Physics, University of the Punjab, Lahore, Pakistan}

\author{Waqas}
\affiliation{Centre for High Energy Physics, University of the Punjab, Lahore, Pakistan}

\author{Aftab Ahmad}
\affiliation{Institute of Physics, Gomal University, 29220 D.~I.~Khan, KPK, Pakistan}

\author{Itzel Luviano Soto}
\affiliation{Facultad de Ingenier\'{i}a Civil, Universidad Michoacana de
San Nicol\'{a}s de Hidalgo, Morelia, Michoac\'{a}n, Mexico}

\author{Alfredo Raya}
\affiliation{Facultad de Ingenier\'{i}a El\'{e}ctrica, Universidad Michoacana de
San Nicol\'{a}s de Hidalgo, Morelia, Michoac\'{a}n, Mexico}
\affiliation{Centro de Ciencias Exactas, Universidad del B\'{i}o-B\'{i}o,
Chill\'{a}n, Chile}

\date{\today}

%==============================================================================
\begin{abstract}
We compute the charmonium spectrum and a set of decay observables with a
physics-informed quantum neural network, a hybrid model in which a
parameterized three-qubit circuit, evaluated on a classical simulator,
represents the reduced radial wave function of the nonrelativistic
Schr\"odinger equation. The loss function combines the Schr\"odinger residual
with normalization, boundary, and orthogonality penalties, so radial
excitations follow one after another from the same ansatz. The
Coulomb-plus-linear potential with the smeared spin-spin interaction of the
Barnes--Godfrey--Swanson model is solved variationally, and the spin-orbit and
tensor terms enter at first order in perturbation theory. We obtain 36 levels in the $S$, $P$, $D$,
and $F$ waves, up to the $4S$, $3P$, $2D$, and $2F$ multiplets. From the same
wave functions we extract the radial wave function and its derivative at the
origin, leptonic and two-photon widths, and electric and magnetic dipole
transition widths. We assess the quantum solver by comparing its masses with direct diagonalization and by comparing the predicted masses below the open-charm threshold with experiment. We also compare the calculated electric dipole transition widths with measured widths where available.
\end{abstract}


\maketitle

%==============================================================================
\section{Introduction}
\label{sec:intro}

Heavy quarkonium remains one of the cleanest laboratories for the confining
sector of quantum chromodynamics (QCD). The charm quark is heavy enough for a
nonrelativistic potential description to make sense, and light enough for
relativistic and spin-dependent effects to show up clearly in the spectrum. A
single family of states therefore probes the passage from one-gluon exchange at
short distances to linear confinement at long distances.

Potential models built on this picture describe charmonium below the
open-charm threshold with very few parameters~\cite{Eichten1978,
GodfreyIsgur1985,Barnes2005,Deng2017}. A Coulomb-plus-linear central potential
fixes the gross structure. Spin-spin, spin-orbit, and tensor interactions, which
follow from one-gluon exchange and from the Lorentz structure assigned to
confinement, split the multiplets. In this region the levels are narrow and well
separated, and a single-channel Schr\"odinger equation gives masses and wave
functions accurate to a few tens of MeV. Above the $D\bar D$ threshold the
situation is different. Coupling to pairs of open-charm mesons shifts the
masses, generates hadronic widths, and mixes the quark-antiquark component with
the two-meson continuum, so a static potential provides only a baseline for the
higher states. Decay observables add a demanding test in both regions. Leptonic
and two-photon widths depend on the wave function at the origin. Electric dipole
widths depend on radial matrix elements that sample the whole wave function, and
hindered magnetic dipole transitions depend on small overlaps that are sensitive
to the position of the radial nodes. A solver can reproduce the masses and still
fail these tests if it distorts the wave functions.

Neural networks entered this problem as trial functions for differential
eigenvalue equations. Lagaris and collaborators showed that a feed-forward
network, combined with a trial form that satisfies the boundary conditions, can
approximate bound states of the Schr\"odinger equation, and they extended the
idea to ordinary and partial differential equations in
general~\cite{Lagaris1997,Lagaris1998}. Sugawara paired a network ansatz with a
genetic algorithm~\cite{Sugawara2001}, and Mutuk applied a network solver to the
Cornell potential to obtain spin-averaged spectra of charmonium, bottomonium,
and $B_c$ mesons~\cite{Mutuk2019Cornell}. The physics-informed neural network
(PINN) framework~\cite{Raissi2019} made the governing equation part of the loss
function. Jin, Mattheakis, and Protopapas adapted it to eigenvalue problems by
promoting the energy to a trainable parameter and adding normalization and
orthogonality penalties that steer the network toward successive
eigenstates~\cite{Jin2022}. Some of us used a network of this kind to solve the
Schr\"odinger equation with an effective potential for the charmonium
spectrum~\cite{Mahmood2024}.

Quantum algorithms for the same class of problems are more recent. The
variational quantum eigensolver (VQE)~\cite{Peruzzo2014} and its extensions to
excited states~\cite{Higgott2019} prepare a parameterized state on a quantum
register and minimize the expectation value of a Hamiltonian written as a sum
of Pauli operators. Gallimore and Liao applied this approach to a Cornell model
of spin-averaged $S$-wave charmonium~\cite{Gallimore2023}. They computed the
ground state on IBM hardware, corrected depolarizing noise with zero-noise
extrapolation, and obtained excited states through orthogonalization on a
noiseless simulator. Woloshyn took the Barnes--Godfrey--Swanson model with its
smeared spin-spin interaction, determined the $^{1}S_0$, $^{3}S_1$, and
$^{1}P_1$ levels with variational quantum imaginary time evolution, evaluated
magnetic and electric dipole transition amplitudes with swap and Hadamard tests,
and studied readout and gate error mitigation on simulators and on an IBM
device~\cite{Woloshyn2023}. Mart\'inez de Arenaza and Llanes-Estrada carried the
Cornell model over to triply heavy baryons, with the quantum processor acting as
a small diagonalizer whose statistical error proved negligible next to the
uncertainties of the few-body approximation~\cite{MartinezdeArenaza2024}. In
all of these studies the Hamiltonian is projected onto a truncated basis,
usually of harmonic-oscillator states, and the size of that basis sets both the
number of qubits and the radial resolution. None of them includes the
spin-orbit and tensor interactions, and with them the fine structure of the
$P$, $D$, and $F$ multiplets.

Here we take a different route. Instead of encoding a Hamiltonian matrix, we
use a parameterized quantum circuit as a function
approximator~\cite{Schuld2015,Biamonte2017} for the reduced radial wave
function, in the spirit of the classical PINN. The radial coordinate enters the
circuit through angle embedding. The expectation value of a Pauli observable is
multiplied by an envelope that fixes the behavior at the origin and at large
distances, and the loss of Ref.~\cite{Jin2022}, supplemented by a boundary
penalty, is evaluated classically on a radial grid. We call this hybrid model a
physics-informed quantum neural network (PIQNN). Because the circuit represents
a continuous function of $r$, the radial resolution is not tied to the number
of qubits. The price is that the Hamiltonian is never encoded in the quantum
register, and each evaluation of the wave function or of its derivatives
requires its own circuit execution. All circuits in this work run on a
classical simulator.

With this model we solve the Coulomb-plus-linear potential together with the
smeared spin-spin interaction of the Barnes--Godfrey--Swanson
model~\cite{Barnes2005}, and we add its spin-orbit and tensor terms at first
order in perturbation theory. The outcome is the complete set of 36
levels in the $S$, $P$, $D$, and $F$ waves, up to the $4S$, $3P$, $2D$, and
$2F$ multiplets. From the same wave functions we compute the radial wave
function and its derivative at the origin, the leptonic and two-photon widths,
and the electric and magnetic dipole transition widths, and we compare them
with the compilation of the Particle Data Group~\cite{PDG2024}. Each result is
checked against two references, a direct diagonalization of the same
Hamiltonian and a classical PINN trained with the same loss. The comparison is
computational as well. For every partial wave we report the number of qubits,
the circuit depth, the trainable parameters, the circuit evaluations, and the
wall-clock time, and we examine how the gradient variance depends on qubit
number and circuit depth in view of the barren plateau
problem~\cite{McClean2018}. On a classical simulator the PIQNN is the most
expensive of the three solvers, and we document that cost in detail rather than
claim an efficiency the data do not support.

Section~\ref{sec:model} presents the potential, the perturbative treatment of
the spin-dependent terms, and the PIQNN. Section~\ref{sec:benchmark} validates
the method on the harmonic oscillator and against direct diagonalization. The
spectrum appears in Sec.~\ref{sec:spectrum} and the decay observables in
Sec.~\ref{sec:observables}. Section~\ref{sec:computational} examines computational cost, convergence, gradient
variance, and scaling. Section~VII presents the conclusions.

\section{Theoretical framework}
\label{sec:model}

\subsection{Effective potential}
\label{sec:potential}

We describe the charm-anticharm system with the nonrelativistic radial
Schr\"odinger equation
\begin{equation}
  \left[-\frac{1}{2\mu}\frac{d^{2}}{dr^{2}}
        +\frac{L(L+1)}{2\mu r^{2}}
        +V(r)\right] u(r) = E\, u(r),
  \label{eq:radial}
\end{equation}
where $u(r)=rR(r)$ is the reduced radial wave function, $\mu=m_c/2$ is the
reduced mass, and $E$ is the binding energy, so that the meson mass is
$M=2m_c+E$. We adopt the potential of Barnes, Godfrey, and
Swanson~\cite{Barnes2005},
\begin{align}
  V(r) &= -\frac{4\alpha_s}{3r} + b\, r
   + \frac{32\pi\alpha_s}{9m_c^{2}}
     \left(\frac{\sigma}{\sqrt{\pi}}\right)^{3}
     e^{-\sigma^{2}r^{2}}\,\bm{S}_c\!\cdot\!\bm{S}_{\bar c} \nonumber\\
  &\quad + \frac{1}{m_c^{2}}\left(\frac{2\alpha_s}{r^{3}}-\frac{b}{2r}\right)
     \bm{L}\!\cdot\!\bm{S}
   + \frac{4\alpha_s}{m_c^{2}r^{3}}\,T .
  \label{eq:potential}
\end{align}
The first two terms form the central Coulomb-plus-linear potential. The third
is a Gaussian-smeared spin-spin contact interaction, and the last two are the
spin-orbit and tensor interactions, where the scalar character of confinement
produces the term proportional to $b$. The spin matrix elements are
\begin{align}
  \langle \bm{S}_c\!\cdot\!\bm{S}_{\bar c}\rangle &= \tfrac{1}{2}S(S+1)-\tfrac{3}{4},\\
  \langle \bm{L}\!\cdot\!\bm{S}\rangle &= \tfrac{1}{2}\left[J(J+1)-L(L+1)-S(S+1)\right],
\end{align}
and the diagonal matrix elements of the tensor operator in the $^{3}L_J$
states with $L\geq 1$ are
\begin{equation}
  \langle T\rangle =
  \begin{cases}
    -\dfrac{L}{6(2L+3)}, & J = L+1,\\[6pt]
    +\dfrac{1}{6}, & J = L,\\[6pt]
    -\dfrac{L+1}{6(2L-1)}, & J = L-1 .
  \end{cases}
  \label{eq:tensor}
\end{equation}
Both the spin-orbit and the tensor terms vanish for spin singlets and for $S$
waves. For the $^{3}P_J$ multiplet, Eq.~\eqref{eq:tensor} gives
$\langle T\rangle=-1/3$, $1/6$, and $-1/30$ for $J=0$, 1, and 2. The
off-diagonal tensor element that couples $^{3}S_1$ and $^{3}D_1$ is discussed
in Sec.~\ref{sec:observables}.

We use the parameters of Ref.~\cite{Barnes2005}, $\alpha_s=0.5461$,
$b=0.1425\GeV^{2}$, $\sigma=1.0946\GeV$, and $m_c=1.4794\GeV$, which were
fitted there to the masses of the established charmonium states.

\subsection{Treatment of the spin-dependent terms}
\label{sec:singular}

The spin-orbit and tensor terms of Eq.~\eqref{eq:potential} behave as $r^{-3}$
at short distances. In the channels where they are attractive the full
Hamiltonian is unbounded from below, and any variational method applied to it
collapses toward arbitrarily negative energies. Following
Ref.~\cite{Barnes2005}, we split the potential into a zeroth-order part, made of
the Coulomb, linear, and smeared spin-spin terms, and a perturbation, made of
the spin-orbit and tensor terms. The zeroth-order part is regular at the origin
and depends on the quantum numbers only through $L$ and $S$, so the circuit
solves one radial problem for each pair $(L,S)$ and yields the eigenvalues
$E^{(0)}_{nLS}$ and the wave functions $u_{nLS}(r)$. The masses follow as
\begin{equation}
  M(n\,^{2S+1}L_J) = 2m_c + E^{(0)}_{nLS}
    + \langle V_{LS}\rangle_{nLS} + \langle V_{T}\rangle_{nLS},
  \label{eq:perturbative}
\end{equation}
where each expectation value is the product of a spin matrix element and a
radial integral over $u_{nLS}^{2}(r)$. Spin singlets and triplets with the same
$n$ and $L$ therefore have different radial wave functions, while the members of
a triplet multiplet share one. Where no confusion arises we drop the label $S$
and write $u_{nL}$.

No regularization of the $r^{-3}$ terms is needed in this scheme. Near the
origin $u_{nLS}(r)\propto r^{L+1}$, so the integrand of
$\langle r^{-3}\rangle_{nLS}$ behaves as $r^{2L-1}$ and the integral converges
for every $L\geq 1$, which are the only channels where these terms contribute.

\subsection{Physics-informed quantum neural network}
\label{sec:piqnn}

The trial wave function for the $n$th state of orbital angular momentum $L$
is
\begin{equation}
  u_{nL}(r) = r^{L+1}\, e^{-\gamma r}\, \mathcal{N}(r;\bm{\theta}),
  \label{eq:ansatz}
\end{equation}
where the envelope fixes the behavior at the origin and the exponential decay
at large $r$, $\gamma>0$ is a trainable parameter, and
$\mathcal{N}(r;\bm{\theta})$ is the output of a hybrid quantum-classical
network. A classical input layer maps the radial coordinate to one angle per
qubit, $x_i(r)=a_i r + c_i$ for $i=1,\dots,n_q$, and these angles are loaded
into an $n_q$-qubit register by angle embedding,
\begin{equation}
  |\phi(r)\rangle = \bigotimes_{i=1}^{n_q} R_x\big(x_i(r)\big)\,|0\rangle .
\end{equation}
A variational unitary $U(\bm{\theta}_q)=\prod_{\ell=1}^{n_\ell}
W_\ell(\bm{\theta}_\ell)$ follows, where each layer $W_\ell$ applies a general
single-qubit rotation with three angles to every qubit and then a ring of
CNOT gates. A classical output layer combines the Pauli-$Z$ expectation values
of the individual qubits,
\begin{equation}
  \mathcal{N}(r;\bm{\theta}) = \beta_0 + \sum_{i=1}^{n_q} \beta_i\,
  \langle\phi(r)|\,U^{\dagger}(\bm{\theta}_q)\, Z_i\, U(\bm{\theta}_q)\,
  |\phi(r)\rangle .
  \label{eq:qnn}
\end{equation}
The set $\bm{\theta}$ collects the quantum angles $\bm{\theta}_q$, the input
weights $a_i,c_i$, the output weights $\beta_i$, and $\gamma$. In the
configuration used throughout this work, $n_q=3$ and $n_\ell=6$, which gives
54 quantum and 11 classical parameters. Together with the energy $E$, also
trained, the model has 66 parameters.

For each pair $(L,S)$ the parameters and the eigenvalue are found by minimizing
\begin{align}
  \mathcal{L}_{n} &= \frac{1}{N_r}\sum_{j=1}^{N_r}
     \Big[\hat{H}_L u_{nL}(r_j) - E\, u_{nL}(r_j)\Big]^{2} \nonumber\\
  &\quad + \lambda_1\Big[\int_0^{r_{\max}}\! u_{nL}^{2}\,dr - 1\Big]^{2}
   + \lambda_2\, u_{nL}(r_{\max})^{2} \nonumber\\
  &\quad
   + \lambda_3 \sum_{k<n}\Big[\int_0^{r_{\max}}\! u_{nL}\,u_{kL}\, dr\Big]^{2},
  \label{eq:loss}
\end{align}
where $\hat{H}_L$ is the operator on the left-hand side of
Eq.~\eqref{eq:radial} with the zeroth-order potential, the $r_j$ are $N_r$
collocation points in $(0,r_{\max}]$, and the integrals are evaluated by
quadrature on the same grid. The first term is the residual of the
Schr\"odinger equation, the second fixes the normalization, the third enforces
the decay at the edge of the domain, and the last keeps the state orthogonal to
the $n-1$ lower states of the same $(L,S)$, which are trained first and then held
fixed. The normalization and orthogonality penalties follow the eigenvalue
formulation of Jin, Mattheakis, and Protopapas~\cite{Jin2022}. Our additions
are the envelope of Eq.~\eqref{eq:ansatz}, which builds the boundary behavior
at the origin into the ansatz, and the explicit penalty at $r_{\max}$. Because
the orthogonality term excludes the states already found, radial excitations
are obtained in sequence without bracketing the energy, and each new training
starts from the parameters of the previous state. The second derivative in
$\hat{H}_L u$ is computed by automatic differentiation through the simulated
circuit. On quantum hardware the same derivatives with respect to the input
angles would have to be estimated with parameter-shift rules, which multiplies
the number of circuit executions per collocation point.

Angle embedding makes $\mathcal{N}(r;\bm{\theta})$ a truncated Fourier series
in the embedded angles, with frequencies set by the number of encoding
gates~\cite{Schuld2021}. A smooth wave function multiplied by the envelope of
Eq.~\eqref{eq:ansatz} is well suited to such a representation, and the affine
input layer lets the training adjust the period of the series to the radial
scale of each state. The gradient variance of this circuit as a function of
qubit number and depth is analyzed in Sec.~\ref{sec:barren_plateau}.

\begin{figure}[H]
    \centering
    \includegraphics[width=0.95\columnwidth]{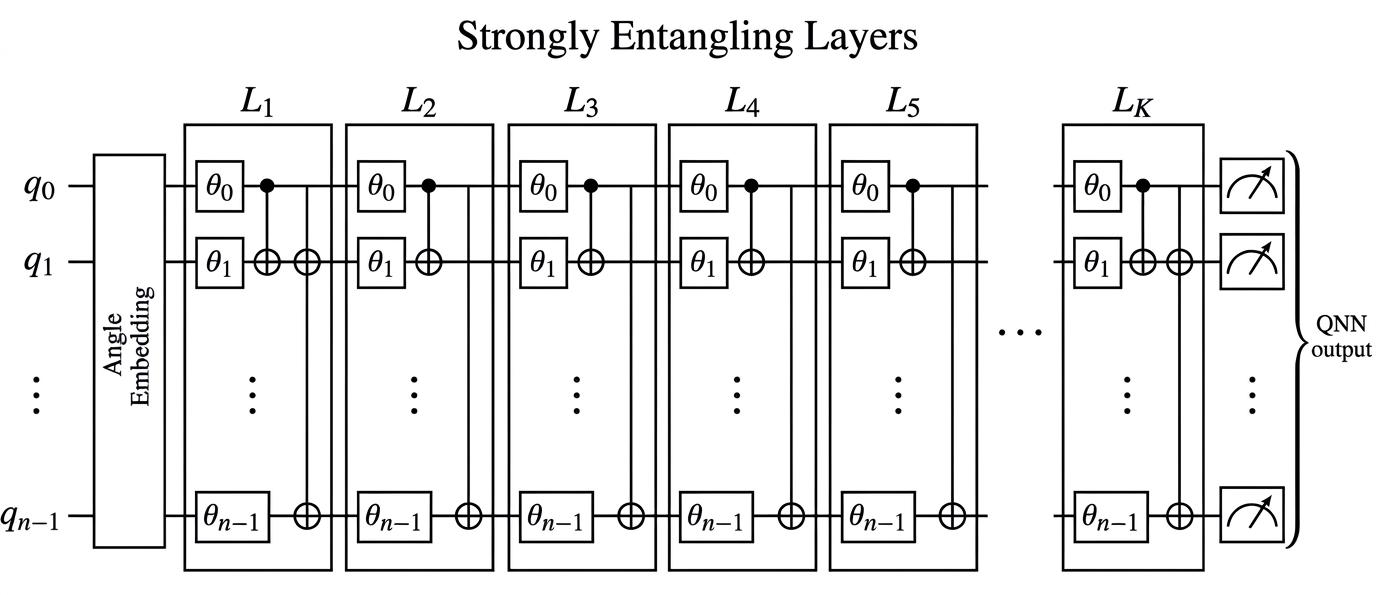}
    \caption{Quantum part of the PIQNN for $n_q=3$. The radial coordinate,
    after the classical input layer, enters through angle embedding, followed
    by variational layers of single-qubit rotations and a ring of CNOT gates.
    The Pauli-$Z$ expectation values of the three qubits feed the classical
    output layer of Eq.~\eqref{eq:qnn}. Where the k is number of layers and n is the number of qubits which are in out case the n=3 and k=6}
    \label{fig:qnn_circuit}
\end{figure}

%==============================================================================
\section{Validation}
\label{sec:benchmark}

\subsection{One-dimensional harmonic oscillator}

The one-dimensional harmonic oscillator, with exact eigenvalues
$E_n=\hbar\omega(n+\tfrac{1}{2})$, provides a first test of the training
procedure. Table~\ref{tab:sho} compares the three lowest eigenvalues obtained
with the classical PINN and with the PIQNN against the exact values. Both
networks reach a relative accuracy better than $10^{-3}$, and the PIQNN error
stays below $5\times10^{-5}$ for the three states.

\begin{table}[H]
\centering
\caption{Eigenvalues of the one-dimensional harmonic oscillator in units
$\hbar=m=\omega=1$. Here $t$ is the wall-clock training time and $N_{\rm ep}$ the
number of training epochs for each state.}
\setlength{\tabcolsep}{3pt}
\renewcommand{\arraystretch}{1.1}
\small
\label{tab:sho}
\begin{tabular}{lccc|cc|cc}
\hline
State & Exact & PINN & PIQNN &
\multicolumn{2}{c|}{PINN} &
\multicolumn{2}{c}{PIQNN} \\
($n$)& & & & $t$ (s) & $N_{\rm ep}$ & $t$ (s) & $N_{\rm ep}$ \\
\hline
0 & 0.5 & 0.500019 & 0.500016 & 90 & 10706 & 12340 & 3000 \\
1 & 1.5 & 1.500549 & 1.500017 & 45 & 3309  & 6789 & 3000 \\
2 & 2.5 & 2.500767 & 2.500041 & 30 & 2870  & 5430 & 3000 \\
\hline
\end{tabular}
\end{table}

\subsection{Direct diagonalization of the same Hamiltonian}
\label{sec:baseline}

The charmonium problem has no closed-form solution, so the quantum results need
an exact numerical reference for the same Hamiltonian. We solve the radial eigenvalue problem using the matrix Numerov
method~\cite{Pillai2012}. The reduced radial wave function
satisfies \(u(0)=u(r_{\max})=0\). We use \(N=800\) interior points
on a uniform grid with \(r_{\max}=20\,\mathrm{GeV}^{-1}\) and spacing
\(h=r_{\max}/(N+1)\). The kinetic-energy matrix is constructed
from the Numerov second-derivative and weight matrices, and the
Hamiltonian is diagonalized using a symmetric eigensolver. In the
available \({}^{3}F_{4}\) calculation, the spin--orbit and tensor
terms are included directly in the diagonal potential, with
\(r^{-3}\) replaced by \((r^2+r_0^2)^{-3/2}\), where
\(r_0=0.2222\,\mathrm{GeV}^{-1}\). The resulting masses appear in the column MNM of
Table~\ref{tab:spectrum}. This reference measures the accuracy of the quantum
solver; it is not a competitor in speed, and Sec.~\ref{sec:computational}
quantifies the difference in cost.

%==============================================================================
\section{Charmonium spectrum}
\label{sec:spectrum}

Table~\ref{tab:spectrum} lists the 36 levels obtained with the PIQNN together
with the root mean square separation of the quark and the antiquark in each
level. The three members of a spin-triplet multiplet share the same
separation because the spin-orbit and tensor terms enter at first order and do
not modify the radial wave function, while spin singlets and triplets differ
through the spin-spin interaction. For comparison the table also gives the classical PINN result, the
original values of Ref.~\cite{Barnes2005}, the matrix Numerov
diagonalization of Sec.~\ref{sec:baseline}, and the experimental masses of the
states that we assign to each level~\cite{PDG2024}.

\begin{table*}[htb]
\caption{Table~II reports masses generated by the physics-informed quantum
neural network (PIQNN), the classical physics-informed neural
network (PINN), and matrix Numerov diagonalization (MNM).}
\label{tab:spectrum}
\begin{ruledtabular}
\begin{tabular}{llccccccl}
State & $J^{PC}$ & PIQNN & $r_{\rm rms}$ & PINN & BGS~\cite{Barnes2005} & MNM
 & Assignment & Experiment~\cite{PDG2024} \\
\hline
$1\,^{1}S_{0}$ & $0^{-+}$ & 2981.3 & 0.402 & 2981.7 & 2982 & 2984.6 & $\eta_c(1S)$ & 2984.1(4)$^{\dagger}$ \\
$1\,^{3}S_{1}$ & $1^{--}$ & 3089.9 & 0.402 & 3095.3 & 3090 & 3091.8 & $J/\psi$ & 3096.900(6)$^{\dagger}$ \\
$2\,^{1}S_{0}$ & $0^{-+}$ & 3630.3 & 0.855 & 3630.6 & 3630 & 3631.7 & $\eta_c(2S)$ & 3637.7(9) \\
$2\,^{3}S_{1}$ & $1^{--}$ & 3671.8 & 0.855 & 3686.1 & 3672 & 3672.9 & $\psi(2S)$ & 3686.097(11)$^{\dagger}$ \\
$3\,^{1}S_{0}$ & $0^{-+}$ & 4043.3 & 1.224 & 4044.5 & 4043 & 4044.2 & --- & --- \\
$3\,^{3}S_{1}$ & $1^{--}$ & 4071.9 & 1.224 & 4040.0 & 4072 & 4072.5 & $\psi(4040)$ & 4039(1)$^{\dagger}$ \\
$4\,^{1}S_{0}$ & $0^{-+}$ & 4383.8 & 1.544 & 4386.1 & 4384 & 4384.6 & --- & --- \\
$4\,^{3}S_{1}$ & $1^{--}$ & 4406.8 & 1.544 & 4415.0 & 4406 & 4406.9 & $\psi(4415)$ & 4415(5)$^{\dagger}$ \\
\hline
$1\,^{1}P_{1}$ & $1^{+-}$ & 3516.0 & 0.683 & 3525.5 & 3516 & 3515.6 & $h_c(1P)$ & 3525.37(14) \\
$1\,^{3}P_{0}$ & $0^{++}$ & 3429.0 & 0.683 & 3414.9 & 3424 & 3423.4 & $\chi_{c0}(1P)$ & 3414.71(30)$^{\dagger}$ \\
$1\,^{3}P_{1}$ & $1^{++}$ & 3502.2 & 0.683 & 3510.7 & 3505 & 3512.2 & $\chi_{c1}(1P)$ & 3510.67(5)$^{\dagger}$ \\
$1\,^{3}P_{2}$ & $2^{++}$ & 3549.4 & 0.683 & 3558.3 & 3556 & 3547.6 & $\chi_{c2}(1P)$ & 3556.17(7)$^{\dagger}$ \\
$2\,^{1}P_{1}$ & $1^{+-}$ & 3933.8 & 1.079 & 3934.4 & 3934 & 3933.6 & --- & --- \\
$2\,^{3}P_{0}$ & $0^{++}$ & 3898.1 & 1.079 & 3851.9 & 3852 & 3868.9 & --- & --- \\
$2\,^{3}P_{1}$ & $1^{++}$ & 3921.8 & 1.079 & 3925.6 & 3925 & 3933.2 & --- & --- \\
$2\,^{3}P_{2}$ & $2^{++}$ & 3965.5 & 1.079 & 3927.2 & 3972 & 3963.5 & $\chi_{c2}(3930)$ & 3922.5(10) \\
$3\,^{1}P_{1}$ & $1^{+-}$ & 4279.8 & 1.414 & 4279.0 & 4279 & 4279.3 & --- & --- \\
$3\,^{3}P_{0}$ & $0^{++}$ & 4256.9 & 1.414 & 4202.0 & 4202 & 4226.0 & --- & --- \\
$3\,^{3}P_{1}$ & $1^{++}$ & 4267.8 & 1.414 & 4266.9 & 4271 & 4279.9 & --- & --- \\
$3\,^{3}P_{2}$ & $2^{++}$ & 4310.1 & 1.414 & 4317.1 & 4317 & 4307.9 & --- & --- \\
\hline
$1\,^{1}D_{2}$ & $2^{-+}$ & 3799.8 & 0.900 & 3799.0 & 3799 & 3799.4 & --- & --- \\
$1\,^{3}D_{1}$ & $1^{--}$ & 3780.7 & 0.900 & 3769.9 & 3785 & 3780.1 & $\psi(3770)$ & 3773.7(7) \\
$1\,^{3}D_{2}$ & $2^{--}$ & 3800.8 & 0.900 & 3800.0 & 3800 & 3800.4 & $\psi_2(3823)$ & 3823.51(34) \\
$1\,^{3}D_{3}$ & $3^{--}$ & 3806.2 & 0.900 & 3806.0 & 3806 & 3805.8 & $\psi_3(3842)$ & 3842.71(20) \\
$2\,^{1}D_{2}$ & $2^{-+}$ & 4158.0 & 1.262 & 4158.0 & 4158 & 4157.6 & --- & --- \\
$2\,^{3}D_{1}$ & $1^{--}$ & 4135.5 & 1.262 & 4159.0 & 4142 & 4135.3 & $\psi(4160)$ & 4191(5) \\
$2\,^{3}D_{2}$ & $2^{--}$ & 4158.4 & 1.262 & 4158.0 & 4158 & 4158.2 & --- & --- \\
$2\,^{3}D_{3}$ & $3^{--}$ & 4166.4 & 1.262 & 4167.0 & 4167 & 4166.0 & --- & --- \\
\hline
$1\,^{1}F_{3}$ & $3^{+-}$ & 4027.0 & 1.088 & 4025.2 & 4026 & 4025.6 & --- & --- \\
$1\,^{3}F_{2}$ & $2^{++}$ & 4028.6 & 1.088 & 4028.3 & 4029 & 4028.4 & --- & --- \\
$1\,^{3}F_{3}$ & $3^{++}$ & 4029.0 & 1.088 & 4028.7 & 4029 & 4028.7 & --- & --- \\
$1\,^{3}F_{4}$ & $4^{++}$ & 4022.0 & 1.088 & 4021.6 & 4021 & 4021.5 & --- & --- \\
$2\,^{1}F_{3}$ & $3^{+-}$ & 4350.9 & 1.426 & 4349.9 & 4350 & 4349.9 & --- & --- \\
$2\,^{3}F_{2}$ & $2^{++}$ & 4349.8 & 1.426 & 4346.3 & 4351 & 4349.7 & --- & --- \\
$2\,^{3}F_{3}$ & $3^{++}$ & 4352.6 & 1.426 & 4352.2 & 4352 & 4352.3 & --- & --- \\
$2\,^{3}F_{4}$ & $4^{++}$ & 4348.3 & 1.426 & 4344.9 & 4348 & 4347.9 & --- & --- \\
\end{tabular}
\end{ruledtabular}
\end{table*}

For the eight states below the \(D\bar D\) threshold, the PIQNN
masses have a root-mean-square deviation of \(9.5\,\mathrm{MeV}\)
from the experimental masses listed in Table~II. The largest
signed deviations are \(-14.3\,\mathrm{MeV}\) for \(\psi(2S)\)
and \(+14.3\,\mathrm{MeV}\) for \(\chi_{c0}(1P)\).
The predicted \(\chi_{c2}(1P)-\chi_{c0}(1P)\) splitting is
\(120.4\,\mathrm{MeV}\), compared with \(141.5\,\mathrm{MeV}\)
from the experimental entries.

Across all 36 levels, the root-mean-square difference between
the PIQNN and MNM masses is \(7.9\,\mathrm{MeV}\). The largest
absolute difference is \(30.9\,\mathrm{MeV}\) for \(\chi_{c0}(3P)\),
followed by \(29.2\,\mathrm{MeV}\) for \(\chi_{c0}(2P)\).

\subsection{Assignments above the $D\bar D$ threshold}
\label{sec:assignments}

The identification of the $1D$ states deserves a comment. The $\psi(3770)$ is
the natural candidate for the $1\,^{3}D_1$ level, with an admixture of
$2\,^{3}S_1$ discussed in Sec.~\ref{sec:sdmixing}. The $\psi_2(3823)$, with
$J^{PC}=2^{--}$, and the $\psi_3(3842)$, with $3^{--}$, match the quantum
numbers of the $1\,^{3}D_2$ and $1\,^{3}D_3$ levels, and both are narrow
although they lie above the $D\bar D$ threshold. For $\psi_2(3823)$ the decay
into two pseudoscalar mesons is forbidden by parity, and the $D\bar D^{*}$
channel opens only above its mass. For $\psi_3(3842)$ the decay into $D\bar D$
is allowed but requires an $F$ wave, and the centrifugal barrier keeps the
width at a few MeV. The model places these two levels at
3800.8 and 3806.2~MeV, which is 23 and 37~MeV below the
measured masses, and it predicts a $^{3}D_3$--$^{3}D_2$ splitting of about
5~MeV against an observed 19~MeV. The same underestimate appears in
Ref.~\cite{Barnes2005} and signals that the spin-orbit structure of the
$D$ waves is not well constrained by the fit, which used mostly $S$- and
$P$-wave states.

Among the higher levels we assign the $\psi(4040)$, $\psi(4160)$, and
$\psi(4415)$ to $3\,^{3}S_1$, $2\,^{3}D_1$, and $4\,^{3}S_1$, and the
$\chi_{c2}(3930)$ to $2\,^{3}P_2$, following common practice in potential
models~\cite{Barnes2005}. The $\chi_{c1}(3872)$ is not assigned. It lies within
1~MeV of the $D^{0}\bar D^{*0}$ threshold, and its properties point to a large
meson-meson component that a single-channel potential model cannot describe.

\subsection{Open-charm threshold}
\label{sec:threshold}

Using the Particle Data Group masses~\cite{PDG2024}, the
neutral \(D^0\bar{D}^0\) and charged \(D^+D^-\) thresholds are
\(3729.7\,\mathrm{MeV}\) and \(3739.3\,\mathrm{MeV}\), respectively.
The neutral \(D^0\bar{D}^{*0}\) threshold is \(3871.7\,\mathrm{MeV}\).
Above the lowest threshold, charmonium states can couple to pairs
of charmed mesons when their quantum numbers permit it ~\cite{Man2024}. Whether a given level is affected depends
on its quantum numbers as much as on its mass. A pair of pseudoscalar mesons in
relative orbital angular momentum $\ell$ has $J=\ell$ and $P=C=(-1)^{\ell}$, so
only the natural-parity series $0^{++}$, $1^{--}$, $2^{++}$, $3^{--}$, and
$4^{++}$ can decay into $D\bar D$. States with other quantum numbers, such as
$\eta_{c2}(1D)$ and $\psi_2(1D)$, remain stable against open-charm decay until
the $D\bar D^{*}$ threshold near 3871.7~MeV.

We therefore separate the spectrum into three groups. Below 3729.7~MeV the
levels are bound against strong decay into charmed mesons, and we treat their
masses as quantitative predictions of the model. Between this threshold and
the $D\bar D^{*}$ threshold lie the $1D$ levels. The $\psi_2(3823)$ and
$\psi_3(3842)$ are narrow, so the comparison with them is informative, while
the $\psi(3770)$, with a width of about 27~MeV dominated by $D\bar D$, must be
compared with its coupling to that channel in mind. Above
about 3.87~GeV, where the $3S$, $4S$, $2P$, $3P$, $2D$, and $F$-wave levels of
Table~\ref{tab:spectrum} lie, the masses describe the confining dynamics in the
absence of open-flavor channels. They serve as a reference for coupled-channel
calculations, not as predictions of physical resonances, and we do not use them
to judge the accuracy of the solver against experiment.

\begin{figure*}[htbp]
    \centering
    \includegraphics[width=0.95\textwidth]{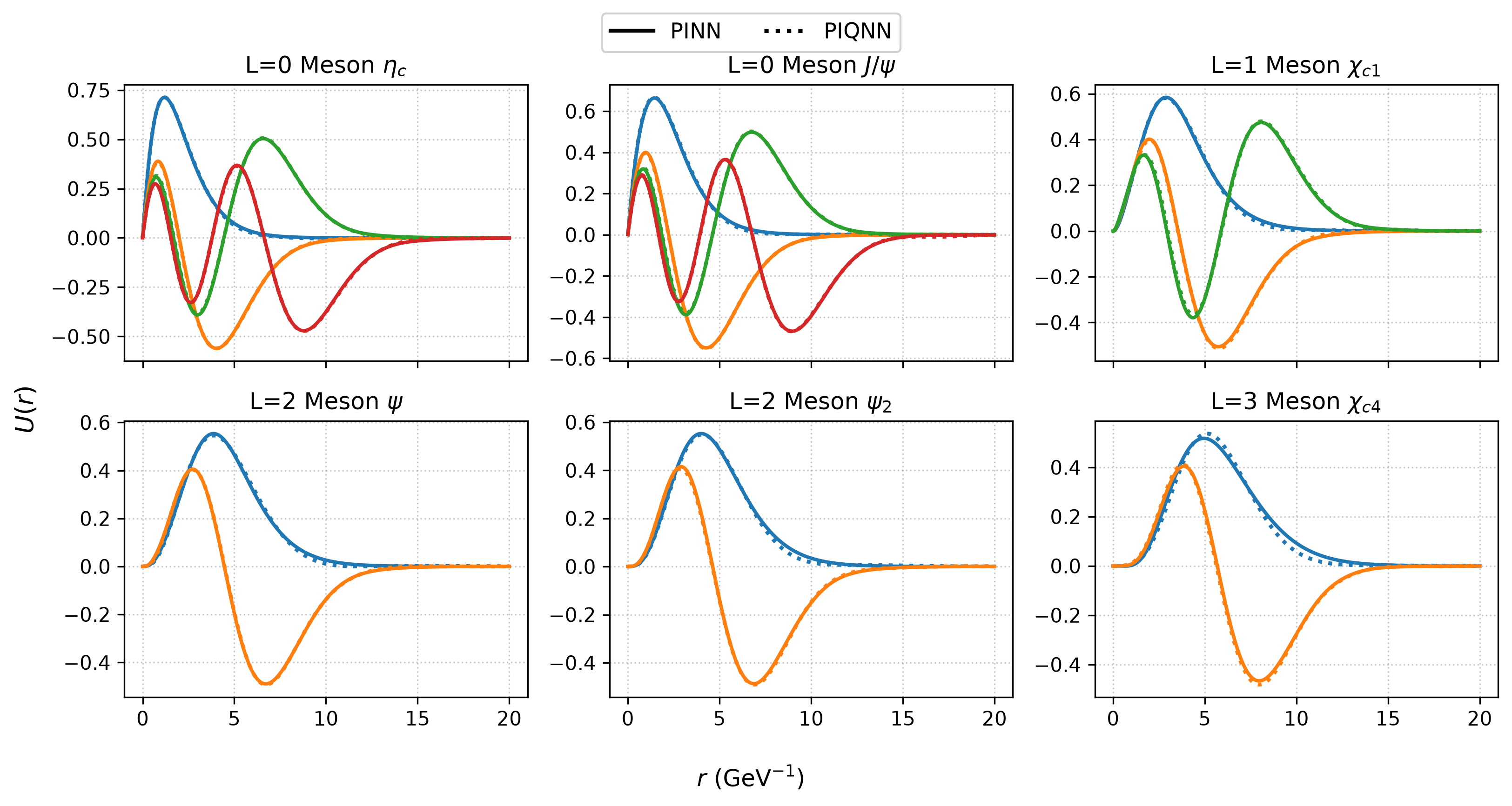}
    \caption{Reduced radial wave functions $u(r)$ for the $S$-, $P$-, $D$-,
    and $F$-wave channels whose lowest members are $\eta_c$, $J/\psi$,
    $\chi_{c1}$, $\psi(3770)$, $\psi_2$, and $\chi_{c4}$. Solid lines show the
    classical PINN and dotted lines the PIQNN. The legend in each panel identifies the radial excitations
by their \(nL\) labels.}
    \label{fig:results-compare}
\end{figure*}

\begin{figure*}
    \centering
    \includegraphics[width=0.95\textwidth]{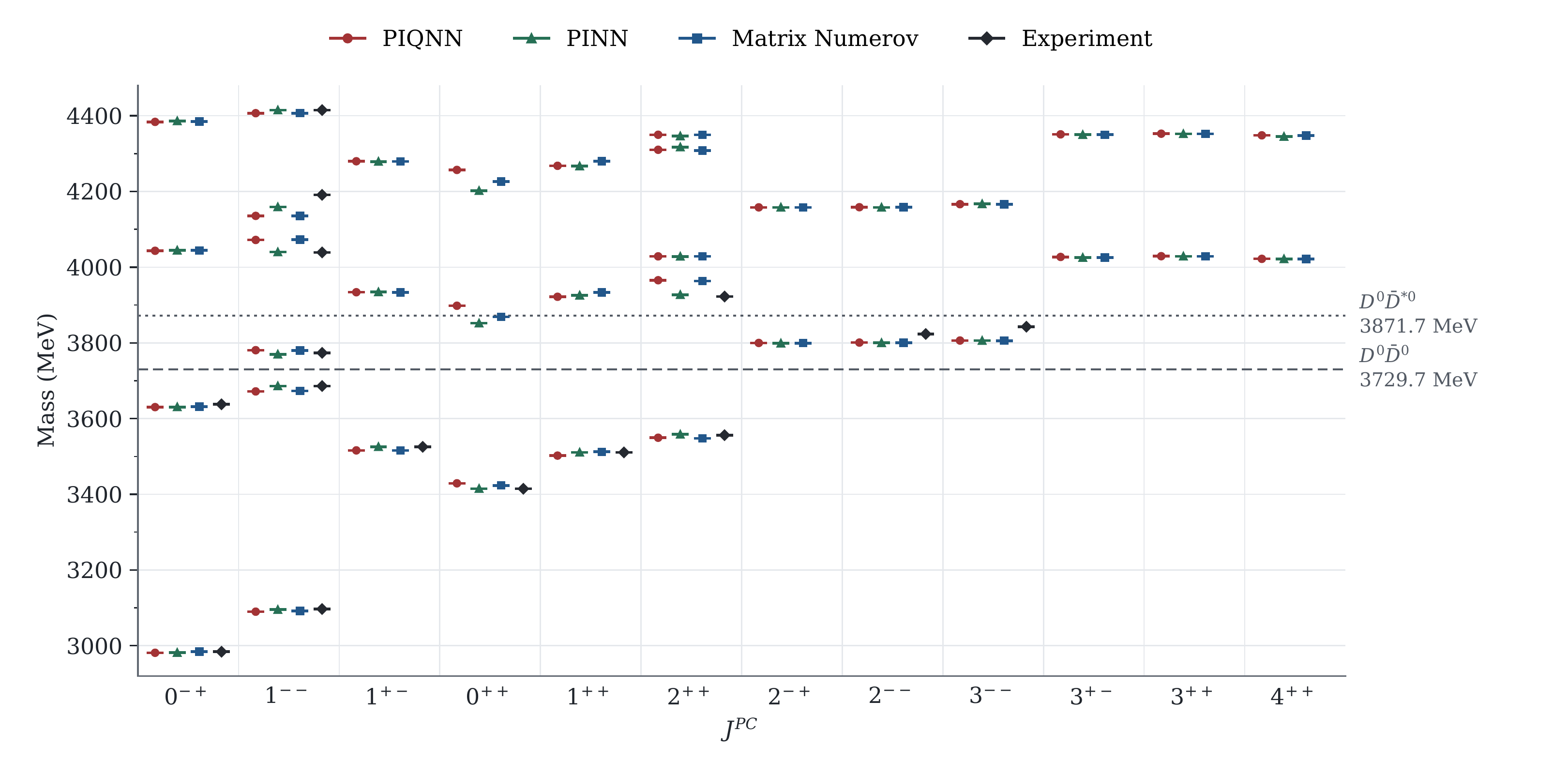}
    \caption{Charmonium mass spectrum grouped by \(J^{PC}\). Red circles,
green triangles, and blue squares denote the PIQNN, PINN, and matrix
Numerov (MNM) masses, respectively. Black diamonds denote experimental
masses where available~\cite{PDG2024}. The dashed and dotted
horizontal lines mark the neutral \(D^0\bar{D}^0\) and
\(D^0\bar{D}^{*0}\) thresholds at \(3729.7\,\mathrm{MeV}\) and
\(3871.7\,\mathrm{MeV}\), respectively.}
    \label{fig:charmonium_spectrum}
\end{figure*}

%==============================================================================
\section{Decay observables}
\label{sec:observables}

The wave functions carry more information than the eigenvalues, and the
observables of this section test them in complementary ways. Annihilation
widths probe the short-distance region through the wave function at the
origin, electric dipole widths probe the whole radial profile, and magnetic
dipole transitions probe the overlap of states with different spin. All of them
follow from the same PIQNN wave functions used for the spectrum.

\subsection{Wave function at the origin and spatial extent}

For $S$ waves the annihilation widths depend on $|R(0)|^{2}$, the limit of
$u(r)/r$ as $r\to0$, and for $P$ waves on $|R'(0)|^{2}$, the limit of
$u(r)/r^{2}$. Both limits are extracted from a low-order polynomial fit over the
innermost grid points rather than from a single point, because the relative
error of the network output is largest where the wave function is smallest.
Table~\ref{tab:origin} collects the results.

\begin{table}[htb]
\caption{Radial wave function at the origin for $S$ waves and its derivative
for $P$ waves, from the PIQNN.}
\label{tab:origin}
\begin{ruledtabular}
\begin{tabular}{lclc}
State & $|R(0)|^{2}$ (GeV$^{3}$) & State & $|R'(0)|^{2}$ (GeV$^{5}$) \\
\hline
$1S$ & 1.3915 & $1P$ & 0.08398 \\
$2S$ & 0.7644 & $2P$ & 0.11277 \\
$3S$ & 0.6246 & $3P$ & 0.13313 \\
$4S$ & 0.5586 &      &         \\
\end{tabular}
\end{ruledtabular}
\end{table}

The root mean square separation in Table~\ref{tab:spectrum} grows from 0.40~fm
in the $1S$ level to 1.54~fm in the $4S$ level. The size of the meson itself,
measured from its center of mass, is half these values. The \(3S\) and \(4S\) states have root-mean-square
quark--antiquark separations greater than \(1\,\mathrm{fm}\).
Lattice QCD with dynamical quarks shows that the static energy
levels off at large separations as the string breaks through
light quark--antiquark pair creation ~\cite{Bali2005StringBreaking}. The linear
potential of Eq.~\eqref{eq:potential} keeps rising at those distances, which is
a second reason, independent of the open-charm thresholds, to treat the
highest levels with caution.

\subsection{Leptonic and two-photon widths}

The electronic width of a vector state follows from the Van Royen--Weisskopf
formula~\cite{VanRoyen1967} with its first-order QCD
correction~\cite{Barbieri1975},
\begin{equation}
  \Gamma(V\to e^{+}e^{-}) = \frac{4\alpha^{2}e_c^{2}}{M_V^{2}}\,|R(0)|^{2}
     \left(1-\frac{16\alpha_s}{3\pi}\right),
  \label{eq:leptonic}
\end{equation}
and the two-photon width of a pseudoscalar state is
\begin{equation}
  \Gamma(^{1}S_0\to\gamma\gamma) = \frac{3\alpha^{2}e_c^{4}}{m_c^{2}}\,|R(0)|^{2}
     \left(1-\frac{20-\pi^{2}}{3}\,\frac{\alpha_s}{\pi}\right),
  \label{eq:twophoton}
\end{equation}
where the coefficient $(20-\pi^{2})/3\simeq3.38$ is the first-order
correction for the pseudoscalar channel~\cite{Barbieri1979}.

\begin{table*}[htb]
\caption{Annihilation widths in keV. LO is the leading-order result. The NLO
columns include the first-order QCD correction evaluated with the coupling of
the potential, $\alpha_s=0.5461$, and with the coupling at the charm mass
scale. The last two columns give the ratio of each vector width to that of the
$J/\psi$, in which the QCD correction cancels.}
\label{tab:annihilation}
\begin{ruledtabular}
\begin{tabular}{lcccccc}
Process & LO & \multicolumn{2}{c}{NLO} & Exp.~\cite{PDG2024}
  & \multicolumn{2}{c}{$\Gamma/\Gamma_{J/\psi}$} \\
 & & $\alpha_s=0.5461$ & $\alpha_s(m_c)$ & & Th. & Exp. \\
\hline
$J/\psi\to e^{+}e^{-}$    & 13.79 & 1.005 & 5.53 & 5.53(10)$^{\dagger}$ & 1 & 1 \\
$\psi(2S)\to e^{+}e^{-}$  &  5.37 & 0.391 & 2.15 & 2.33(4)$^{\dagger}$  & 0.389 & 0.421(11) \\
$\psi(4040)\to e^{+}e^{-}$&  3.57 & 0.260 & 1.43 & 0.86(7)$^{\dagger}$  & 0.259 & 0.156(13) \\
$\psi(4415)\to e^{+}e^{-}$&  2.72 & 0.199 & 1.09 & 0.58(7)$^{\dagger}$  & 0.197 & 0.105(13) \\
\hline
$\eta_c(1S)\to\gamma\gamma$ & 20.06 & 8.21 & 12.45 & 5.1(4) & & \\
$\eta_c(2S)\to\gamma\gamma$ & 11.02 & 4.51 & 6.84 & --- & & \\
$\eta_c(3S)\to\gamma\gamma$ &  9.01 & 3.68 & 5.59 & --- & & \\
\end{tabular}
\end{ruledtabular}
\end{table*}

At leading order the $J/\psi$ width exceeds the measured value by a factor of
2.5. With the coupling of the potential, $\alpha_s=0.5461$, the first-order
correction multiplies it by 0.073 and leaves a width five times too small. A
correction of 93\% means that the perturbative series is not under control at
this value of the coupling, and the result should not be read as a prediction.
The coupling fitted to a static potential absorbs nonperturbative effects over
distances of a few tenths of a fermi, whereas the annihilation vertex is a
short-distance process governed by the coupling at a scale of order $m_c$. We evaluate the short-distance coupling in the
\(\overline{\mathrm{MS}}\) scheme. Starting from the PDG value
\(\alpha_s^{(5)}(M_Z)=0.1180\)~\cite{PDG2024}, we use
four-loop running and three-loop matching from five to four
active flavors at \(4.18\,\mathrm{GeV}\). At the scale
\(\mu=1.4794\,\mathrm{GeV}\), set by the model charm-quark mass,
this gives \(\alpha_s^{(4)}(\mu)=0.353\). The resulting
first-order correction factors are \(0.401\) for the vector
widths and \(0.621\) for the pseudoscalar widths. The predicted \(\eta_c(1S)\) two-photon width of
\(12.45\,\mathrm{keV}\) exceeds the 2024 PDG fit of
\(5.1(4)\,\mathrm{keV}\) and is closer to the value of
\(11.3(1.4)\,\mathrm{keV}\) inferred by BESIII from
\(J/\psi\to\gamma\eta_c\) data~\cite{BESIII2025EtaCGammaGamma}. Equation~(11)
uses the PIQNN vector-meson masses from Table~II, while
Eq.~(12) uses the model charm-quark mass
\(m_c=1.4794\,\mathrm{GeV}\).

Ratios of widths avoid most of this uncertainty, since the QCD correction is
common to all vector states at first order. The ratio of the $\psi(2S)$ to the
$J/\psi$ width, 0.389, agrees with the measured 0.421(11) within 8\%. For the
$\psi(4040)$ and $\psi(4415)$ the model overestimates the ratios by factors of
1.7 and 1.9. Both states lie well above the open-charm threshold, and both the
admixture of $D$ waves and the coupling to meson pairs reduce the $S$-wave
component at the origin, so this discrepancy is the expected one for a
single-channel model and not a defect of the wave functions.

\subsection{Electric dipole transitions}

Electric dipole transitions connect states with the same spin and orbital
angular momenta that differ by one unit. In the long-wavelength limit the width
is~\cite{Barnes2005}
\begin{equation}
  \Gamma_{E1} = \frac{4}{3}\,C_{fi}\,e_c^{2}\alpha\, E_\gamma^{3}\,
                \frac{E_f}{M_i}\,
                \left|\langle u_f | r | u_i \rangle\right|^{2},
  \label{eq:e1}
\end{equation}
with the angular factor
\begin{equation}
  C_{fi} = \max(L,L')\,(2J'+1)
  \begin{Bmatrix} L' & J' & S \\ J & L & 1 \end{Bmatrix}^{2},
\end{equation}
We calculate the photon energy and final-meson energy in the
rest frame of the initial meson as
\(E_\gamma=(M_i^2-M_f^2)/(2M_i)\) and \(E_f=M_i-E_\gamma\).
We use the experimental masses listed in Table~II when both
states have experimental assignments. For transitions involving
an unassigned state, we use the PIQNN masses for both states.
The same mass pair is used in the phase-space factor \(E_f/M_i\)
in Eq.~(13). The radial matrix element is evaluated as
\begin{equation}
\langle u_f|r|u_i\rangle=\int_0^\infty u_f(r)\,r\,u_i(r)\,dr.
\end{equation}
For \({}^3P_J\to{}^3S_1\) transitions, Eq.~(14) gives
\(C_{fi}=1/3\) for \(J=0,1,2\).

\begin{table}[htb]
\caption{Electric dipole transition widths in keV. Experimental values marked
with $\dagger$ have not yet been checked against the current edition of the
PDG.}
\label{tab:e1}
\small
\begin{ruledtabular}
\begin{tabular}{lccc}
Transition & $E_\gamma$ (MeV) & $\Gamma$ & Experiment \\
\hline
$\chi_{c0}(1P)\to J/\psi\,\gamma$ & 303.0 & 175.7 & 151(13) \\
$\chi_{c1}(1P)\to J/\psi\,\gamma$ & 389.4 & 334.7 & 288(18) \\
$\chi_{c2}(1P)\to J/\psi\,\gamma$ & 429.6 & 470.4 & 386(24) \\
$h_c(1P)\to\eta_c\,\gamma$        & 499.7 & 651.5 & 470(170) \\
$\psi(2S)\to\chi_{c0}\,\gamma$    & 261.4 &  55.1 & 28.6(1.1) \\
$\psi(2S)\to\chi_{c1}\,\gamma$    & 171.3 &  50.6 & 28.6(1.2) \\
$\psi(2S)\to\chi_{c2}\,\gamma$    & 127.6 &  27.6 & 27.4(1.1) \\
$\psi(3770)\to\chi_{c0}\,\gamma$  & 341.9 & 474.1 & 188(18) \\
$\psi(3770)\to\chi_{c1}\,\gamma$  & 253.9 & 168.0 & 67.7(6.7) \\
$\psi(3770)\to\chi_{c2}\,\gamma$  & 211.3 &   6.1 & \(<17.4\) \\
$\chi_{c0}(2P)\to\psi(2S)\,\gamma$& 219.7 &  77.8 & --- \\
$\chi_{c1}(2P)\to\psi(2S)\,\gamma$& 242.0 & 219.1 & --- \\
$\chi_{c2}(2P)\to\psi(2S)\,\gamma$& 229.3 & 369.1 & --- \\
\end{tabular}
\end{ruledtabular}
\end{table}

The transitions from the $1P$ multiplet to the ground states are overestimated
by 16 to 22\% for the three $\chi_{cJ}$, and the $h_c$ width is compatible with
experiment within its large uncertainty. An overestimate of this size and sign
is the usual outcome of the nonrelativistic dipole operator, and relativistic
corrections to the transition operator together with higher multipoles are the
natural next step~\cite{Deng2017}. The transitions from $\psi(2S)$ behave
differently. The widths into $\chi_{c0}$ and $\chi_{c1}$ exceed the data by a
factor close to two, while the width into $\chi_{c2}$ agrees within 4\%. The
$2S\to1P$ matrix element contains a node of the initial wave function, and its
value results from a cancellation that amplifies any change in the shape of
either state. The $J$ dependence of the discrepancy also indicates that the
spin-orbit and tensor interactions, which here enter only the masses, should
modify the radial wave functions of the $\chi_{cJ}$ states as well. The
$\psi(3770)$ transitions are sensitive to $S$--$D$ mixing, which is not
included in the widths of Table~\ref{tab:e1} and is discussed in
Sec.~\ref{sec:sdmixing}.
\subsection{Magnetic dipole transitions}

Magnetic dipole transitions flip the quark spin and connect states of
different total spin with the same orbital angular momentum. For
$S$-wave states the width is~\cite{Barnes2005}
\begin{equation}
  \Gamma_{M1} = \frac{4}{3}\,\frac{(2J_f+1)\,e_c^{2}\alpha}{m_c^{2}}\,
     E_\gamma^{3}\,\frac{E_f}{M_i}\,
     \left|\langle u_f | j_0(E_\gamma r/2) | u_i \rangle\right|^{2},
  \label{eq:m1}
\end{equation}
where $j_0$ is the spherical Bessel function of order zero. We use the same mass convention as for the electric dipole
transitions. In the rest frame of the initial meson,
\(E_\gamma=(M_i^2-M_f^2)/(2M_i)\) and \(E_f=M_i-E_\gamma\).
For all transitions in Table~VI, the final state has \(J_f=0\),
so the factor \(2J_f+1\) in Eq.~(15) is unity.
\begin{table}[htb]
\caption{Magnetic dipole transitions. The overlap is the radial matrix element
in Eq.~\eqref{eq:m1}. Photon energies are in MeV and widths in keV.}
\label{tab:m1}
\small
\begin{ruledtabular}
\begin{tabular}{lcccc}
Transition & $E_\gamma$ & Overlap & $\Gamma$ & Exp. \\
\hline
$J/\psi\to\eta_c(1S)\gamma$    & 110.7 & 0.998 & 1.880 & 1.31(13) \\
$\psi(2S)\to\eta_c(2S)\gamma$  & 48.1 & 0.999 & 0.138 & 0.21(13) \\
$\psi(2S)\to\eta_c(1S)\gamma$  & 635.2 & 0.061 & 1.707 & 1.05(15) \\
$\psi(4040)\to\eta_c(3S)\gamma$& 28.5 & 0.999 & 0.047 & --- \\
\end{tabular}
\end{ruledtabular}
\end{table}

As an independent check, matrix Numerov diagonalization gives
squared overlaps in the zero-recoil limit of \(0.9826\) for
\(J/\psi\to\eta_c(1S)\gamma\) and \(0.01068\) for
\(\psi(2S)\to\eta_c(1S)\gamma\), in agreement with
Ref.~\cite{Woloshyn2023}. For the hindered transition, the
recoil term increases the overlap amplitude from \(0.1034\)
to \(0.1504\), about a \(46\%\) increase. For the ground-state
transition, the PDG-derived width of \(1.31(13)\,\mathrm{keV}\)
lies below the lattice QCD result of \(2.219\,\mathrm{keV}\)
reported in Ref.~\cite{Colquhoun2023CharmoniumDecays}.

\subsection{$S$--$D$ mixing}
\label{sec:sdmixing}

The tensor interaction connects the $^{3}S_1$ and $^{3}D_1$ channels, so the
physical vector states are mixtures,
\begin{align}
  |\psi(nS)\rangle &= \cos\theta\,|n\,^{3}S_1\rangle
                     - \sin\theta\,|n'\,^{3}D_1\rangle, \\
  |\psi(n'D)\rangle &= \sin\theta\,|n\,^{3}S_1\rangle
                     + \cos\theta\,|n'\,^{3}D_1\rangle .
\end{align}
With the normalization of $T$ implied by Eq.~\eqref{eq:tensor}, the operator
equals one twelfth of the standard tensor operator
$S_{12}=3(\bm{\sigma}_c\!\cdot\!\hat{\bm{r}})(\bm{\sigma}_{\bar c}\!\cdot\!\hat{\bm{r}})
-\bm{\sigma}_c\!\cdot\!\bm{\sigma}_{\bar c}$, for which
$\langle ^{3}D_1|S_{12}|^{3}S_1\rangle=\sqrt{8}$. The off-diagonal element
between the unmixed states is therefore
\begin{equation}
  \Delta = \frac{4\alpha_s}{m_c^{2}}\,\frac{\sqrt{2}}{6}
  \int_0^{\infty} u_{nS}(r)\,\frac{1}{r^{3}}\,u_{n'D}(r)\,dr ,
  \label{eq:sdmix}
\end{equation}
which is finite because the integrand behaves as $r$ near the origin. The
spin-spin and spin-orbit terms are diagonal in $L$ and do not contribute.
Diagonalizing the two-by-two mass matrix gives
$\tan 2\theta = 2\Delta/(M_D-M_S)$, with $M_S$ and $M_D$ the unmixed masses.
For the \(2\,{}^3S_1\)--\(1\,{}^3D_1\) pair, matrix Numerov
wave functions give \(\Delta=2.67\,\mathrm{MeV}\) and
\(\theta=1.35^\circ\) when the radial functions are chosen
positive near the origin. The diagonal masses include the
first-order spin-dependent corrections of Eq.~(6).

Neglecting the direct \(D\)-wave annihilation amplitude and
using the leading-order \(\psi(2S)\) electronic width from
Table~IV, the \(S\)-wave admixture gives
\(\Gamma_{ee}[\psi(3770)]\simeq
\sin^2\theta\,\Gamma_{ee}^{\mathrm{LO}}[\psi(2S)]
=0.0030\,\mathrm{keV}\).
The 2024 PDG fit gives \(0.262(18)\,\mathrm{keV}\)~\cite{PDG2024}.
This comparison shows that the tensor-induced \(S\)-wave
admixture alone accounts for only a small fraction of the
observed width. Phenomenological treatments also consider
the direct \(D\)-wave amplitude and mixing through charmed-meson
channels~\cite{Rosner2001SDMixing}.

%==============================================================================
\section{Computational performance}
\label{sec:computational}

All quantum circuits in this work were simulated on a laptop processor (Intel
Core i7-10810U, 16~GB of memory) with 
numpy                        2.5.2,
pennylane-lightning          0.45.0,
pennylane                    0.45.1,
python                       3.13.15, and
torch                        2.13.0,
 whereas the
classical PINN and the matrix Numerov diagonalization ran on the same machine.
This section reports what the PIQNN costs in that setting, how its training
converges, how its gradients behave as the circuit grows, and how the cost
scales with the number of states, the number of qubits, and the target accuracy.

\subsection{Resources}

The PIQNN uses three qubits and six variational layers, with
18 CNOT gates. Including the input embedding, the circuit depth
is 37 when each general single-qubit rotation is decomposed
into three elementary rotations. During each main training
epoch, the simulator evaluates one batched QNode call over
800 radial inputs. PyTorch differentiates the simulated
wave function by backpropagation.

To estimate the cost on quantum hardware, we consider
three-point radial finite differences for the wave-function
derivatives and two-shift parameter differentiation for the
54 variational angles and three input angles. The three
Pauli-\(Z\) observables share one measurement setting.
Without reusing evaluations across radial points, this
requires \(800\times3[1+2(54+3)]=276{,}000\) circuit
settings per main epoch, or \(1.104\times10^9\) settings
over 4000 main epochs. The warm start adds
\(2.76\times10^7\) settings per excited state. For \(N_s\)
shots per setting, the corresponding number of circuit
executions is the number of settings multiplied by \(N_s\).

\begin{table*}[t]
\caption{Computational resources per state. The PINN is a fully connected
network with two hidden layers of 96 units; the PIQNN is the hybrid model of
Sec.~\ref{sec:piqnn}. Times are wall-clock times on the processor described in
the text. Both networks were trained with the same optimizer and schedule.}
\label{tab:resources}
\begin{ruledtabular}
\begin{tabular}{lcc}
Quantity & PINN & PIQNN \\
\hline
Qubits & --- & 3 \\
Layers & 2 hidden, $1\to96\to96\to1$ & 6 variational \\
Circuit depth after decomposition & --- & 37 \\
Two-qubit gates after decomposition & --- & 18 CNOTs \\
Trainable parameters (quantum) & 9603 & 66 (54) \\
Epochs per state & 4000 & 4000  \\
Warm-start steps per excited state &	600 &	600\\
Training time per state (s), mean & 77 & 1051 \\
Training time per state (s), range over channels & 42--106 & 779--1497 \\
QNode calls per main training epoch	& —	& 1 batched call over 800 radial inputs \\
\hline
Direct diagonalization, time per state (s) & \multicolumn{2}{c}{1.4--1.8} \\
\hline
Optimizer & \multicolumn{2}{c}{Adam ($\beta_1=0.9$, $\beta_2=0.999$,
  $\epsilon=10^{-8}$), gradient clipping at 1.0} \\
Learning rate & \multicolumn{2}{c}{$2\times10^{-3}$, halved after 400 epochs
  without improvement} \\
Stopping criterion & \multicolumn{2}{c}{fixed budget of 4000 epochs} \\
\end{tabular}
\end{ruledtabular}
\end{table*}

\subsection{Convergence of the eigenvalue}

Figure~4 shows the eigenvalue trajectories over 2000 training
iterations for the \(\eta_c(1S)\), \(\eta_c(2S)\), \(J/\psi\),
and \(h_c(1P)\) states. At iteration 2000, the absolute
deviations of the PIQNN from the matrix Numerov references
shown in the figure are \(0.713\), \(0.375\), \(0.429\),
and \(0.0188\,\mathrm{MeV}\), respectively. The corresponding
PINN deviations range from \(0.180\) to \(1.22\,\mathrm{MeV}\).
The production notebook specifies 4000 main training epochs
per state. The errors quoted here refer to the 2000-iteration
trajectories displayed in Fig.~4.

\begin{figure*}[htbp]
    \centering
    \includegraphics[width=1\textwidth]{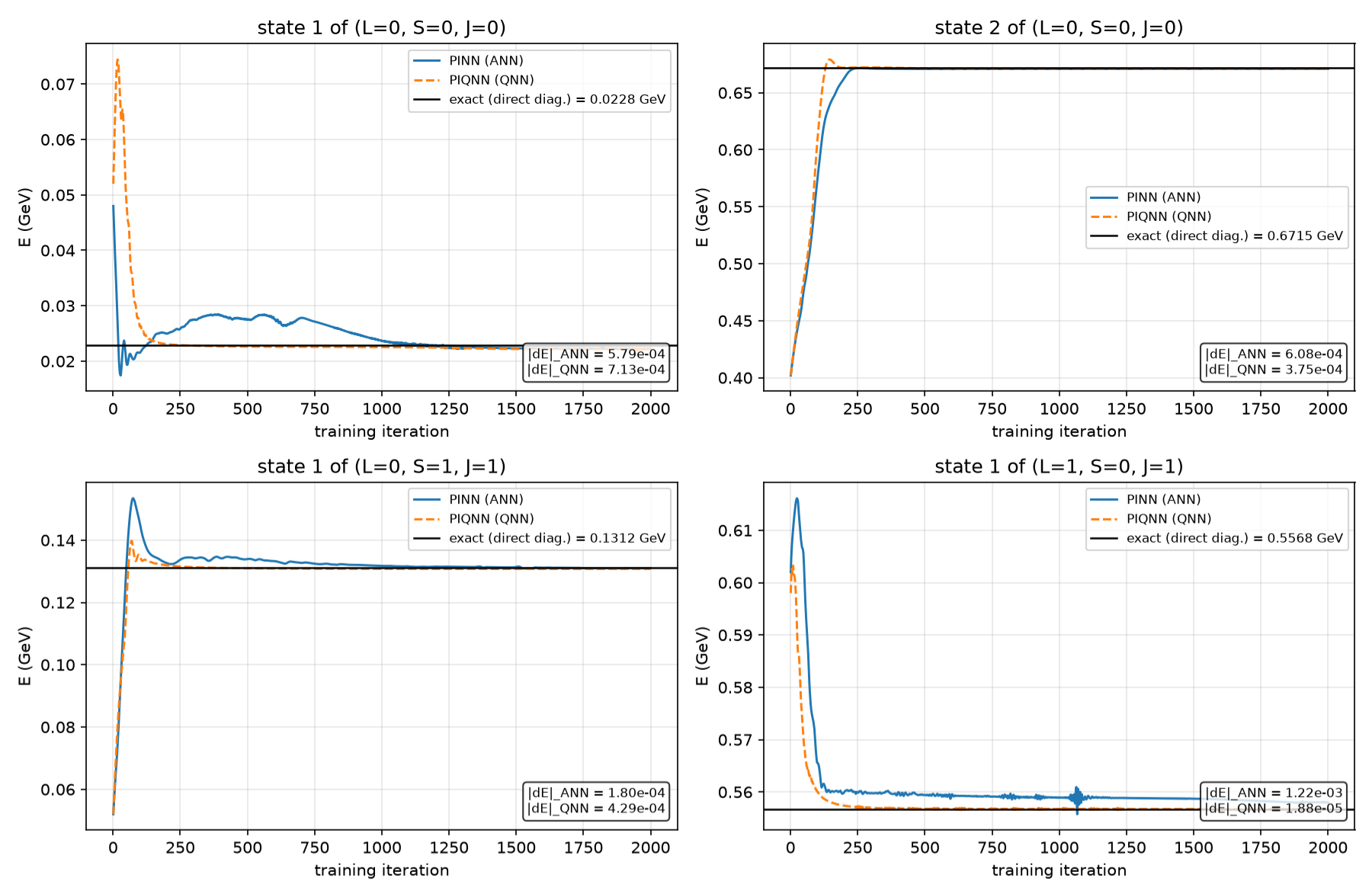}
    \caption{Zeroth-order eigenvalue during training for (a) the $\eta_c$
    ground state, (b) the $\eta_c$ first excited state, (c) the $J/\psi$ ground
    state, and (d) the $h_c$ ground state. Solid lines show the PINN, dashed
    lines the PIQNN, and the horizontal line the matrix Numerov eigenvalue. The boxes report the absolute deviations from the matrix
Numerov reference at iteration 2000, in GeV.
}
    \label{fig:eigenvalues_convergence}
\end{figure*}

\subsection{Gradient variance and barren plateaus}
\label{sec:barren_plateau}

The production PIQNN calculations used three qubits and six
variational layers. For the gradient-variance study, Fig.~5
varies the qubit count at fixed depth, while Fig.~6 varies the
number of layers at a fixed qubit count of three.
Gradient-based training of parameterized circuits can fail because the
variance of the gradient decays exponentially with the number of qubits, the
barren plateau problem~\cite{McClean2018}. For the repeated gradient-variance analysis, we used the
following terms of the \(\eta_c(1S)\) training loss to
compute the circuit-angle gradients at initialization:
\begin{align}
\mathcal{L}_{\mathrm{grad}}
={}&20\sum_{j=1}^{800} w_j
  \bigl[(\hat{H}-E)u(r_j)\bigr]^2
  +10(\mathcal{N}-1)^2 \notag\\
 &+5u(r_{\max})^2+\mathcal{R}[u],
\end{align}
where \(w_j\) are the normalized radial residual weights,
\begin{equation}
\mathcal{N}=\int |u(r)|^2\,dr,\end{equation} and
\begin{equation}
\mathcal{R}[u]
=
\frac{\displaystyle\int
  \left[\frac{|u'(r)|^2}{2\mu}+V(r)|u(r)|^2\right]\,dr}
{\max(\mathcal{N},10^{-12})}.
\end{equation}
The initial eigenvalue \(E=0.05\,\mathrm{GeV}\) was held fixed.
The orthogonality penalty vanishes for the ground state, and
the eigenvalue-matching term uses a detached Rayleigh
quotient, so neither term contributes to the angle gradients.

For each circuit angle \(\theta_k\) and random initialization
\(m\), we evaluated
\begin{equation}
g_{mk}=
\left.
\frac{\partial\mathcal{L}_{\mathrm{grad}}}{\partial\theta_k}
\right|_{\boldsymbol{\theta}=\boldsymbol{\theta}^{(m)}}.
\end{equation}
We computed the sample variance across \(M\) initializations
separately for each angle, then averaged those variances
over the \(P\) trainable circuit angles:
\begin{align}
\bar{g}_k &= \frac{1}{M}\sum_{m=1}^{M}g_{mk},\\
s_k^2 &= \frac{1}{M-1}\sum_{m=1}^{M}(g_{mk}-\bar{g}_k)^2,\\
\overline{V} &= \frac{1}{P}\sum_{k=1}^{P}s_k^2.
\end{align}
Here \(P=3n_qn_\ell\), giving 54 trainable angles for three
qubits and six layers. We used 100 initializations per
distribution and qubit count, and 60 per distribution and
layer count. The circuit angles were sampled either uniformly
on \([0,2\pi)\) or from a normal distribution centered at zero
with a standard deviation of \(0.1\) rad.

\begin{figure}[t]
    \centering
    \includegraphics[width=0.95\columnwidth]{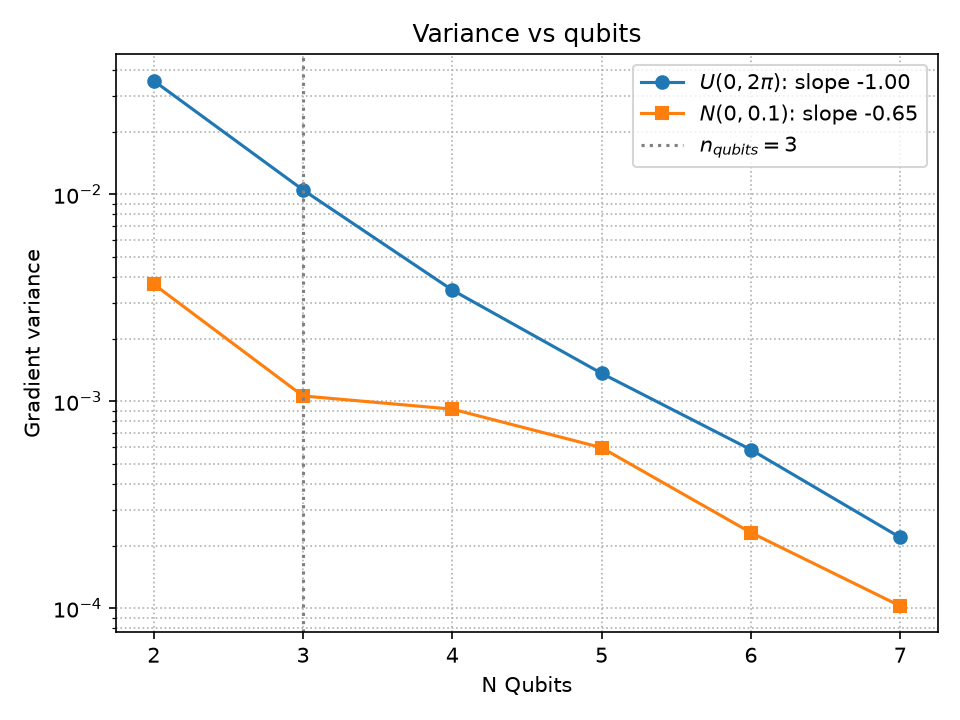}
    \caption{Variance of the loss gradient as a function of the number of
    qubits for six variational layers, from 100 parameter sets per point.
    Circles correspond to uniform initialization in $[0,2\pi)$ and squares to
    normal initialization of width 0.1. Linear fits of the natural logarithm of the gradient variance
against qubit count give slopes of \(-1.00\) and \(-0.65\)
per qubit for uniform and normal initialization, respectively. The dotted line marks the
    three qubits used in this work.}
    \label{fig:barren_qubits}
\end{figure}

\begin{figure}[t]
    \centering
    \includegraphics[width=0.95\columnwidth]{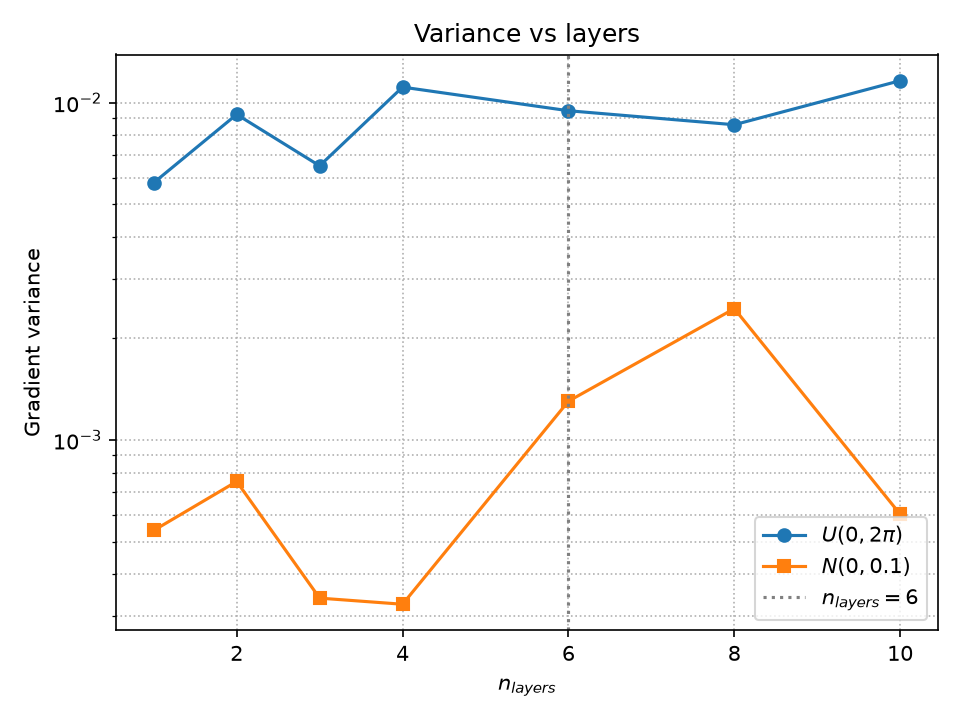}
    \caption{Variance of the loss gradient as a function of the number of
    variational layers for three qubits, from 60 parameter sets per point,
    with the same initializations as in Fig.~\ref{fig:barren_qubits}. The
    dotted line marks the six layers used in this work.}
    \label{fig:barren_depth}
\end{figure}

For uniform initialization the variance falls from $3.5\times10^{-2}$ at two
qubits to $2.2\times10^{-4}$ at seven qubits, close to a decay by a factor $e$
per added qubit (Fig.~\ref{fig:barren_qubits}). The normal initialization
starts lower and decays more slowly, with a slope of $-0.65$. At the production
size of three qubits and six layers the variance is $1.1\times10^{-2}$ for
uniform and $1.1\times10^{-3}$ for normal initialization, and it shows no
systematic trend with depth between one and ten layers
(Fig.~\ref{fig:barren_depth}). At the production circuit size of three qubits and six layers,
the gradient variance is of order \(10^{-2}\) for uniform
initialization and \(10^{-3}\) for normal initialization.
At fixed depth, the gradient variance decreases approximately
exponentially from two to seven qubits for both initializations.
In the three-qubit depth sweep, the variance shows no monotonic
trend over the layer counts tested. The exponential decay with qubit number also
shows that this conclusion does not extend to larger registers, where the same
architecture would need local cost functions, structured initialization, or a
different ansatz.
\subsection{Hardware}

No calculation in this work ran on quantum hardware. The quarkonium
calculations of Refs.~\cite{Gallimore2023,Woloshyn2023} did, with two-qubit
registers and Hamiltonian matrices of dimension four. The PIQNN needs the
wave function and its second derivative at every collocation point, so a
hardware run would require derivative estimates from shifted circuits and a
number of executions per epoch of the order given above. Reducing that number,
for instance with fewer collocation points or with a loss built from
expectation values that a quantum device can estimate directly, is a
prerequisite for a meaningful hardware test.

\subsection{Scaling}
\label{sec:scaling}

Figure~7(a) shows the total wall-clock training time as the
number of requested states increases from one to five. Over
this range, the PIQNN time grows approximately linearly, from
\(109\) to \(839\,\mathrm{s}\), while the PINN time increases
from \(12\) to \(39\,\mathrm{s}\).

Figure~7(b) varies the qubit count with the number of
variational layers fixed at six. The PIQNN training time
increases from about \(45\,\mathrm{s}\) at two qubits to
about \(850\,\mathrm{s}\) at eight qubits, with a steeper
increase beyond five qubits.

In Fig.~7(c), the PIQNN reaches absolute eigenvalue-error
targets of \(10^{-1}\), \(10^{-2}\), and \(10^{-3}\,\mathrm{GeV}\)
in approximately \(1\), \(54\), and \(77\,\mathrm{s}\),
respectively. The PINN reaches each of these targets in
less than one second in this benchmark.

\begin{figure*}[htbp]
    \centering
    \includegraphics[width=1\textwidth]{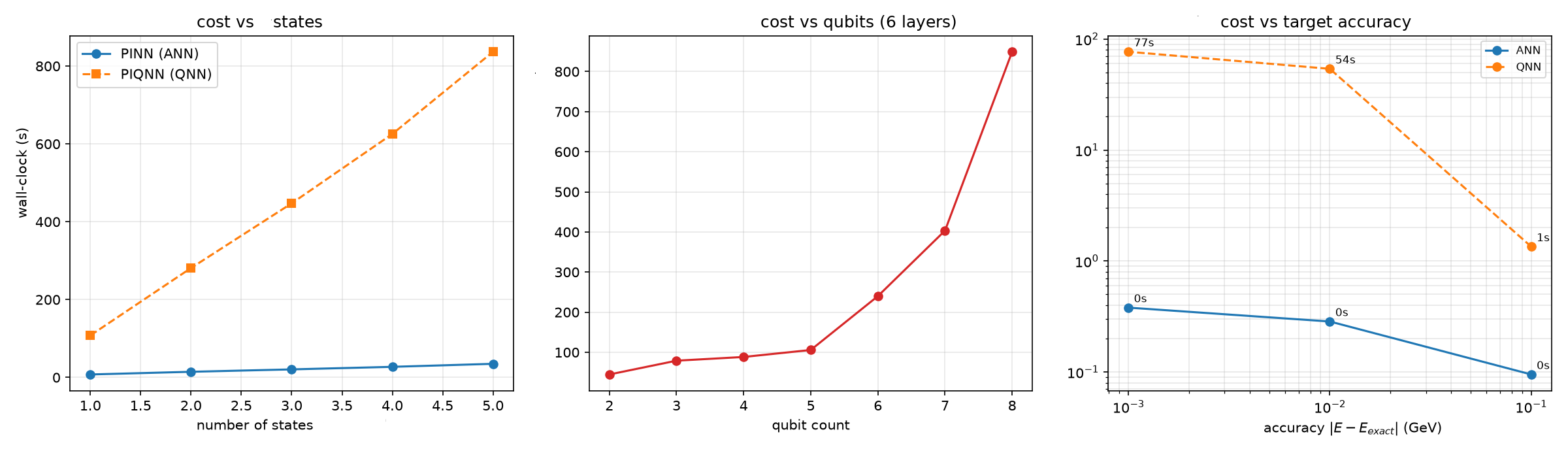}
    \caption{Wall-clock benchmarks. (a) Total PINN and PIQNN
training time versus the number of requested states.
(b) PIQNN training time versus qubit count at a fixed depth
of six variational layers. (c) PINN and PIQNN time to reach
the indicated absolute eigenvalue-error targets.}
    \label{fig:scaling}
\end{figure*}

%==============================================================================
\section{Conclusions}
\label{sec:conclusion}

We have computed the charmonium spectrum and a set of decay observables with a
physics-informed quantum neural network, in which a three-qubit circuit acts as
a function approximator for the radial wave function. Three results stand out.

The PIQNN spectrum includes 36 charmonium levels in the
\(S\), \(P\), \(D\), and \(F\) waves, including the fine
structure generated by the spin--orbit and tensor interactions.
Across the 36 levels, the PIQNN and matrix Numerov masses in
Table~II differ by \(7.9\,\mathrm{MeV}\) in root mean square.
The largest absolute difference is \(30.9\,\mathrm{MeV}\)
for \(\chi_{c0}(3P)\). For the eight states below the
\(D\bar D\) threshold, the PIQNN masses have a root-mean-square
deviation of \(9.5\,\mathrm{MeV}\) from experiment.

The calculated ratio of the \(\psi(2S)\) electronic width to
that of the \(J/\psi\) is \(0.389\), compared with the
experimental value \(0.421(11)\). The model gives larger
ratios than experiment for \(\psi(4040)\) and \(\psi(4415)\).
The radiative transitions probe the radial wave functions
through their matrix elements, which are sensitive to nodal
cancellations and to small overlaps between states.

The three-qubit PIQNN uses 66 trainable parameters, compared
with 9603 for the classical PINN. In the state-count benchmark
of Fig.~7(a), the PIQNN takes longer to train than the PINN.
At fixed circuit depth, the gradient variance decreases
approximately exponentially over the qubit counts examined
in Fig.~5.

The same construction applies to bottomonium with a change of parameters. The
$B_c$ system requires more care, because for unequal masses the spin-orbit
interaction contains an antisymmetric part that mixes the $^{1}P_1$ and
$^{3}P_1$ states, so the perturbative treatment must include that mixing. A
calculation on quantum hardware will require a loss built from quantities that
a device can estimate with a modest number of executions, and that is the step
we consider most important for this line of work.

%==============================================================================
\paragraph{Funding.}
I.L.S. and A.R. Acknowledge support from CIC-UMSNH (M\'exico) under project 18371.
\paragraph{Data and code availability.}
Data and code will be made available upon reasonable request.

\paragraph{Author contributions.}
All authors contributed to modeling and simulation. T.M.\ and A.R.\ conceived
the project and directed the study. T.M., W.A., and A.H.\ implemented the
algorithms and produced the numerical results. I. L. S. and A.R.\ supervised the manuscript
preparation. All authors reviewed and approved the final text.

\paragraph{Conflict of interest.}
The authors declare no conflict of interest.

\bibliographystyle{apsrev4-2}
\bibliography{charmonium}

\end{document}